# Ad-hoc Ma'qeli Script Generation Using Block Cellular Automata

Seyyed Amir Hadi Minoofam[1], Mohammad Mahdi Dehshibi[2], Azam Bastanfard[3] and Parvin Eftekhari[4]

*[1]Department of Electrical and Computer Engineering, Parsian Institute of Higher Education, Qazvin, Iran*
*[2]Department of Computer Engineering, Faculty of Computer and IT, Islamic Azad University, Parand Branch, Parand, Tehran, Iran*
*[3]Department of Computer Engineering, Faculty of Engineering, Islamic Azad University, Karaj Branch, Karaj, Alborz, Iran*
*[4]Department of Computer Engineering, Faculty of Engineering, Islamic Azad University, Shal Branch, Qazvin, Iran*

Although the capability and productivity of Cellular Automata (CA) entice researchers to bring them into focus, a few works have been reported on utilization of CA in the field of script generation. The focus of this research is not only on generating a type of ancient Persian script, so-called Ma'qeli, using block cellular automata with Margolus neighborhood, but also on defining a set of optimum rules in order to reduce the numbers and conditions of generating steps. We also compare three different cellular automata based methods of the script generation and demonstrate that the method presented outperforms other techniques in three aspects, which are the time complexity in word production, simplicity of extracted rules, and possible reusability of the cellular automata rules in generating other script patterns in other languages.

Corresponding Authors: Seyyed Amir Hadi Minoofam & Mohammad Mahdi Dehshibi

# 1. INTRODUCTION

Cellular automata are famous for their intrinsic potential for generating complex patterns [1], [2], [3]. Particularly, Arata et al. [4] made an effort on applying cellular automata with Margolus neighborhood to model an interactive free-form scheme within a 3D Voxel space for designing virtual clay objects. They assumed each Voxel contains a finite state automaton that repeats state transitions according to the conditions of its neighbor Voxels. Typeface and language scripts are yet another type of patterns that stimulate researchers to apply cellular automaton techniques to generate the patterns [5], [6], [7], [8], [9], [10]. Ahuja et al. [11] utilized a number of geometric shapes to tessellate the “Ali[1]” pattern. Moustapha et al. [12] introduced a prototype for performing geometrical transformations with the aim to simulate the design of Kufic square scripts. Ma'qeli script is a type of ancient Persian script with amazing features (refer to Fig.1). However, it was possible to produce only a small number of the script’s patterns using synchronous cellular automata [13].

This paper is focused on generating all forms of the Ma'qeli script with two clear reasons, one of which decidedly more glamorous than the other. The glamorous reason deals with the distinctive features of Persian script, i.e., it is cursive, it depends on the base line, and it is the formal writing typeface of more than 150 million people. All of this has overshadowed the less glamorous side of the reason, which deals with the tessellated nature of Ma'qeli script. This kind of tessellation has more affinity with cellular automata than with any other geometry based computational machines. The focus of this study is not only on generating Ma'qeli script pattern using 2D asynchronous cellular automata and Margolus neighborhood, but also on finding optimum set of rules for this sort of script. In order to show the simplicity and efficiency of the proposed method, a set of experiments is conducted where the capability of both synchronous and asynchronous cellular automata with 1D and 2D structures having different neighborhoods are examined. It was observed in the course of experiments that the contribution towards this study has a number of advantages. Initially, this script, as a graphical primitive, has the capability of being utilized in graphical applications such as computer games, animations, and so forth [14]. Moreover, it will assist industrial applications to show sentences on 7-segments or dot matrix monitors. In short term, an improvement of this research’s understanding can be used as an add-on for a Computer Aided Design (CAD) software to make it applicable in the domain of cultural heritages, handicrafts, and the calligraphies which are woven through the carpets.

---

1 Alī ibn Abī Ṭālib was the cousin and son-in-law of the Islamic prophet Muhammad, and ruled over the Islamic Caliphate from 656 to 661, and was the first male convert to Islam. Sunni Muslims consider Ali the fourth and final of the rightly guided Caliphs, while Shi’a Muslims regard Ali as the rightful successors to Muhammad, all of which are members of the household of Muhammad.

The paper is structured as follows. Section 2 describes preliminary definitions and terminologies. The script generation method is explained in Section 3. Experimental results are presented, and discussed in Section 4, and finally the paper is concluded in Section 5.

## 2. PRELIMINARY DEFINITIONS AND TERMINOLOGIES

The Ma'qeli script is a sort of Persian script which consists of 32 characters. However, it usually appears in 64 different letter’s shapes in four different groups of the Initial, Medial, Final, and Isolated forms. The Ma'qeli characters are constructed based on the squares which resemble the markings of a grid paper. There is no curve in this script and both horizontal and vertical lines have odd length in a grid paper. This kind of alphabet is generally utilized to tile shrines with words such as Allah and Muhammad, and has interesting appearance. In other words, tiling has been done such that only some of these words can be seen in the first impression; however, to look carefully, more words can be recognized in that geometrical object. For instance, an observer could see only three “Ali” in Fig. 1 at first glance, but having a closer look will result in finding six embedded “Ali” in the golden coin.

This interesting feature motivated us to explore whether this script could be effectively used to generate graphical text patterns. Fig. 2 shows all Persian alphabet letters in Ma'qeli script.

As shown in Fig. 2, the characters with similar shapes are grouped together and the only difference between members of these groups is in existence of

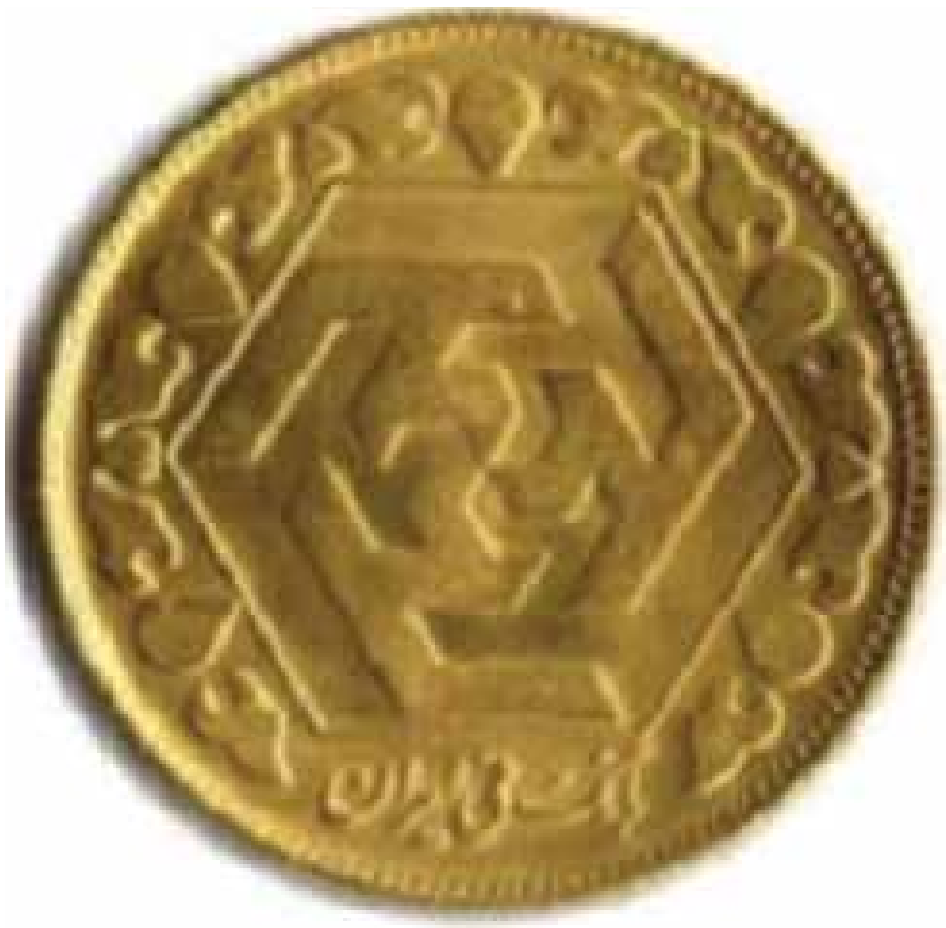

FIGURE 1
Six “Ali” written in Ma'qeli script in a coin such that three are inscribed in shape of hollows and the others are embedded between the hollows.

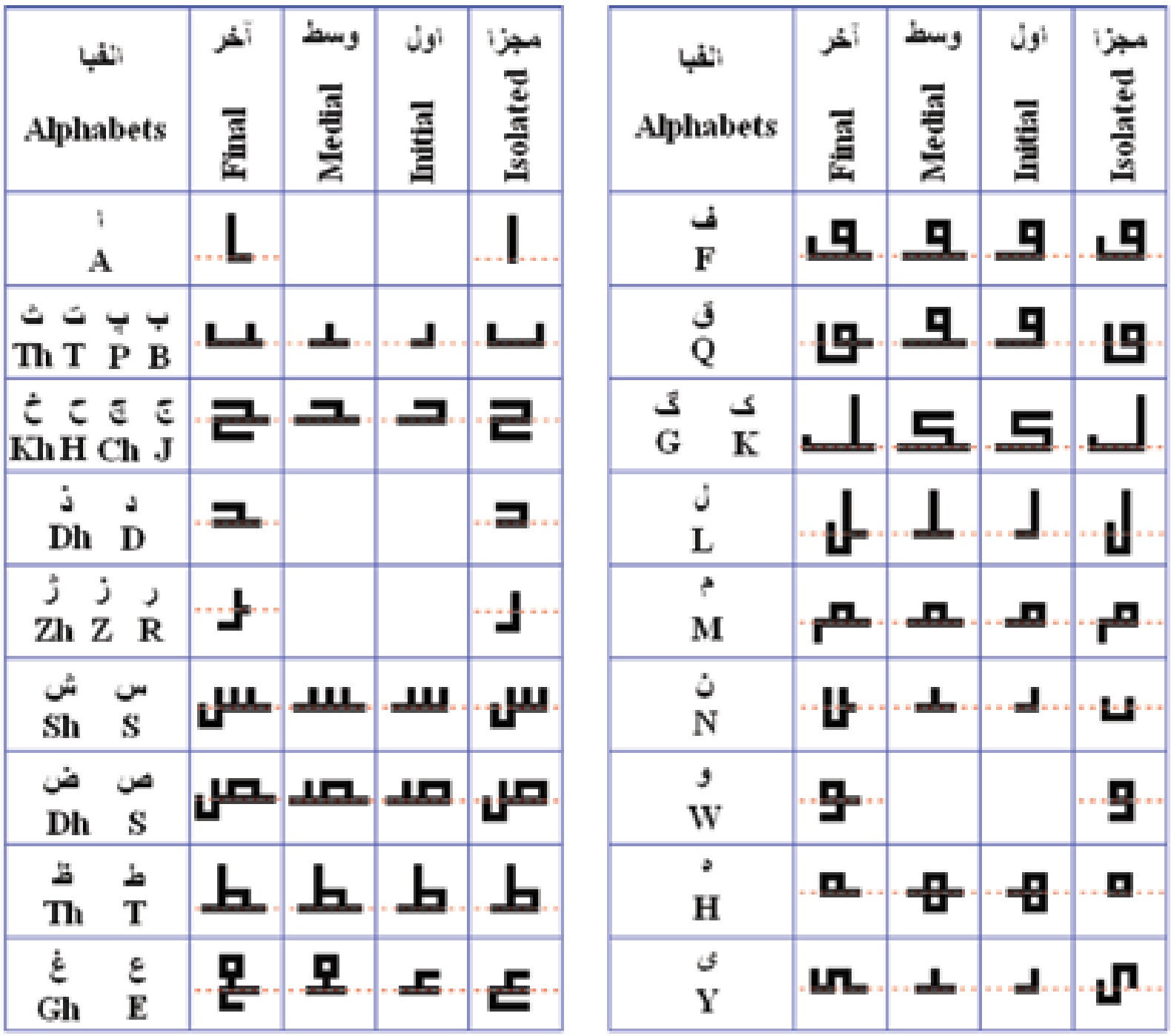

| الفبا Alphabets | آخر Final | وسط Medial | اول Initial | مجزا Isolated |
| --- | --- | --- | --- | --- |
| ا<br>A | ـا | | | ا |
| ب پ ت ث<br>Th T P B | ـٮ | ـٮـ | ٮـ | ٮ |
| ج چ ح خ<br>Kh H Ch J | ـح | ـحـ | حـ | ح |
| د ذ<br>Dh D | ـد | | | د |
| ر ز ژ<br>Zh Z R | ـر | | | ر |
| س ش<br>Sh S | ـس | ـسـ | سـ | س |
| ص ض<br>Dh S | ـص | ـصـ | صـ | ص |
| ط ظ<br>Th T | ـط | ـطـ | طـ | ط |
| ع غ<br>Gh E | ـع | ـعـ | عـ | ع |

(a)

| الفبا Alphabets | آخر Final | وسط Medial | اول Initial | مجزا Isolated |
| --- | --- | --- | --- | --- |
| ف<br>F | ـڡ | ـڡـ | ڡـ | ڡ |
| ق<br>Q | ـٯ | ـٯـ | ٯـ | ٯ |
| ک گ<br>G K | ـک | ـکـ | کـ | ک |
| ل<br>L | ـل | ـلـ | لـ | ل |
| م<br>M | ـم | ـمـ | مـ | م |
| ن<br>N | ـں | ـٮـ | ٮـ | ں |
| و<br>W | ـو | | | و |
| ه<br>H | ـه | ـهـ | هـ | ه |
| ی<br>Y | ـی | ـٮـ | ٮـ | ی |

(b)

FIGURE 2
Persian alphabet letters in Ma'qeli script [15]. The dashed lines show the base lines of each letter.

additional diacritics including dots and lines, the {ش ،س} and {گ ،ک} groups are clarifying examples with respect to the former and the latter differences. Production of a word pattern using the Ma'qeli script can be done by the following meta-rules:

- The positions of each letter with regard to the base line.
- Attaching adequate additional diacritics to letters
- The connection or separation of each letter to/from other ones in a word, and space between each words.
- The expansion of letters and words in both vertical and horizontal directions.
- The square cells which fill a grid paper or tessellate a construction.
- Considering a white space before writing a word as the most important principle of calligraphy.

There are many ways to produce an automatic Ma'qeli pattern generation scheme which covers the mentioned meta-rules. However, proposing a method, which has the capability of establishing a trade-off between the number of rules, constraints, and generation time, is complicated. More pre-cisely, when the number of rules increase, generating patterns in real time would be impossible. In contrast, easing the number of rules irregularly may result in generating chaotic patterns which do not have any encouraging graphical output. 2D asynchronous cellular automata with ingenious properties have the capability of facilitating Ma'qeli script generation through an easy to use way.

A 2D asynchronous cellular automaton consists of cells arranged in a rectangular array, in which space and time are discrete. Each cell has $k$ finite discrete states with varying values between $0$ and $k-1$. At each discrete time step, the states of all cells are updated asynchronously according to a local rule that depends only upon the state of the cell and its neighbors. Although there is no limitation for defining neighbors in two dimensions cellular automata, models of spatial processes usually use one of the only three regular tessellations in the plane which are squares, hexagons, or triangles. The orthogonal neighbors within squares are called the von Neumann neighborhood (Fig. 3a), and those plus the diagonal neighbors are called the Moore neighborhood (Fig. 3b and Fig. 3c). An alternative is the Margolus neighborhood, which is used in Block Cellular Automata [16], and is implemented with two $n \times n$-cell blocked square tessellations. These two square tessellations are offset from each another by one row and one column. Fig. 3d visualizes a specific kind of Margolus neighborhood in which each block consists of $2 \times 2$-cell tessellations.

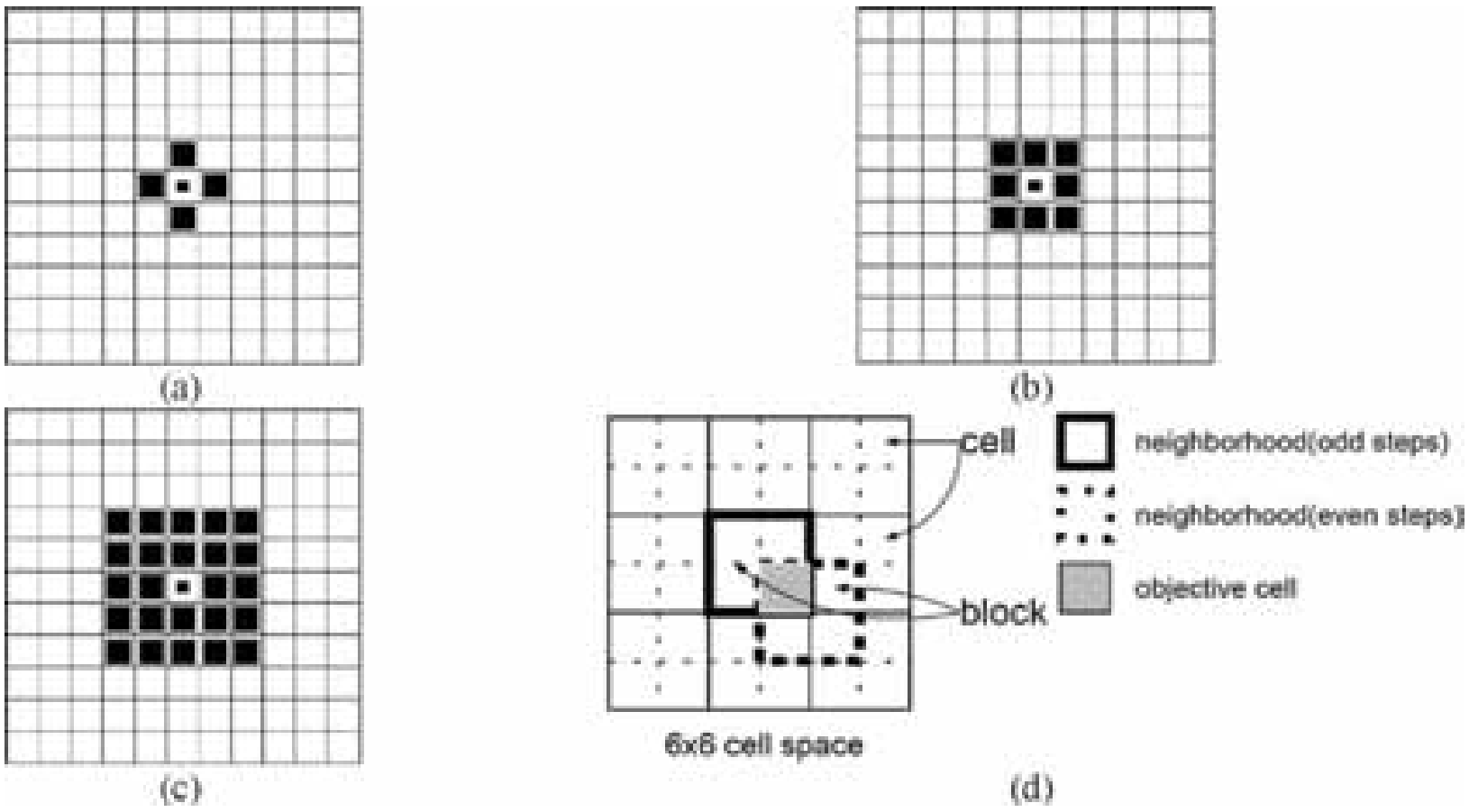

FIGURE 3
Topologies analyzed in the paper are (a) squares with the von Neumann neighborhood, (b) squares with the Moore neighborhood, (c) squares with the extended Moore neighborhood, and (d) the Margolus neighborhood.

# 3. PROPOSED METHOD

As is previously mentioned, letters, words, and sentences expand in two-dimension and this demand inspires us to utilize 2D cellular automata. Since it is important to establish a trade-off between the form of patterns and the number of productive rules, block cellular automata are utilized by dividing the lattice of cells into non-overlapping blocks. Block cellular automata are useful for generating Ma'qeli scripts, since they are straightforward to choose transition rules that obey writing laws and apply them simultaneously and synchronously to a whole block at a time rather than a single cell. In view of the fact that synchronous cellular automata simultaneously apply all transition rules to all blocks, the procedure of script generation encounters serious problems. In order to achieve a correct script generation, we have to be aware of the fact that each rule must be executed in a correct time step. Not only does this type of supervision make rule extraction process difficult, but also it is impossible in some cases. Therefore, in present study we use asynchronous cellular automata to ease both the pattern formation and the rule extraction process.

## 3.1 Ma'qeli Character Generation Using Adaptive Margolus Neighborhood

The proposed block scheme consists of Margolus neighborhood itself in which the lattice is divided into 3×3-cell blocked square tessellations, inasmuch as all Ma'qeli characters can be bounded by such block (Fig. 4). An extension to a standard Margolus neighborhood is proposed which does not need to be shifted by one cell on alternate timestamps and can generate preferable patterns in one timestamp. As shown in Fig. 2, 64 characters are just defined without any additional diacritics. Taking into consideration all of the additional diacritics will result in 114 distinct Persian characters in four different groups. Fig. 4 illustrates three out of 114 characters, which are bounded by a 3×3-block.

In order to extract rules of each 3-cells embedded in a 3×3-block, binary weight is utilized which is illustrated in Fig. 4c. In this example, the letter “ح” fills six 3×3-cells and the binary rules related to this block are 0, 0, 0, 260, 455, 74, 36, 56, and 8, respectively. As is obvious from Fig. 2 and Fig. 4, all of the 114 characters have their own rules, but extracting separated rules for them seems to be not ideal. As the second contribution towards this study, these rules were decreased down to total of 40 ones covering all 114 Ma'qeli characters. These rules are illustrated in Fig. 5 in which four rules are dedicated to put dot(s) on/under a letter.

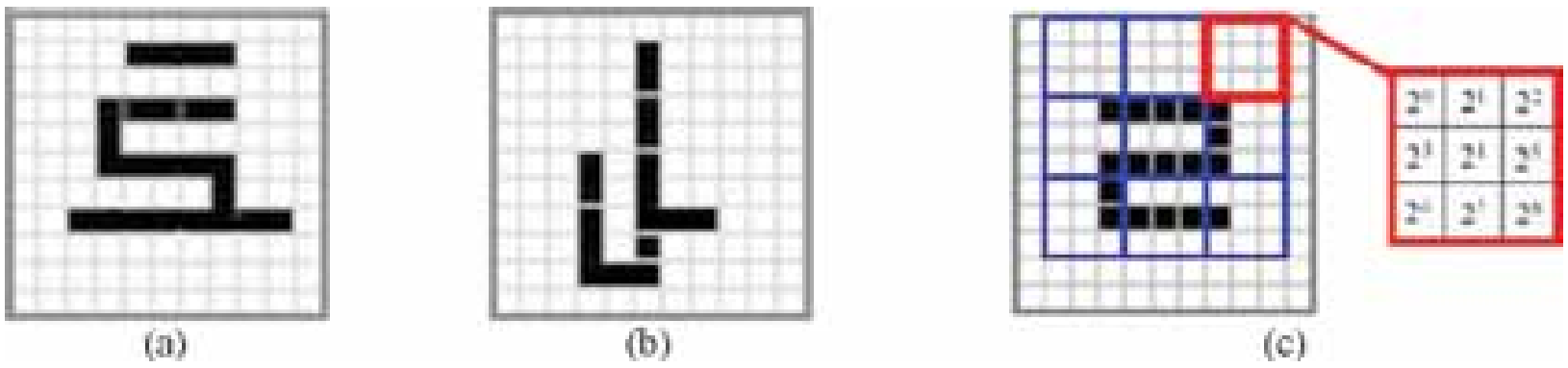

FIGURE 4
Three samples related to the Ma'qeli alphabets which are (a) Gāf in the form of “گ,” (b) Lām in the form of “ل,” and (c) Hā in the form of “ح” where its partition and rule’s numbers are shown.

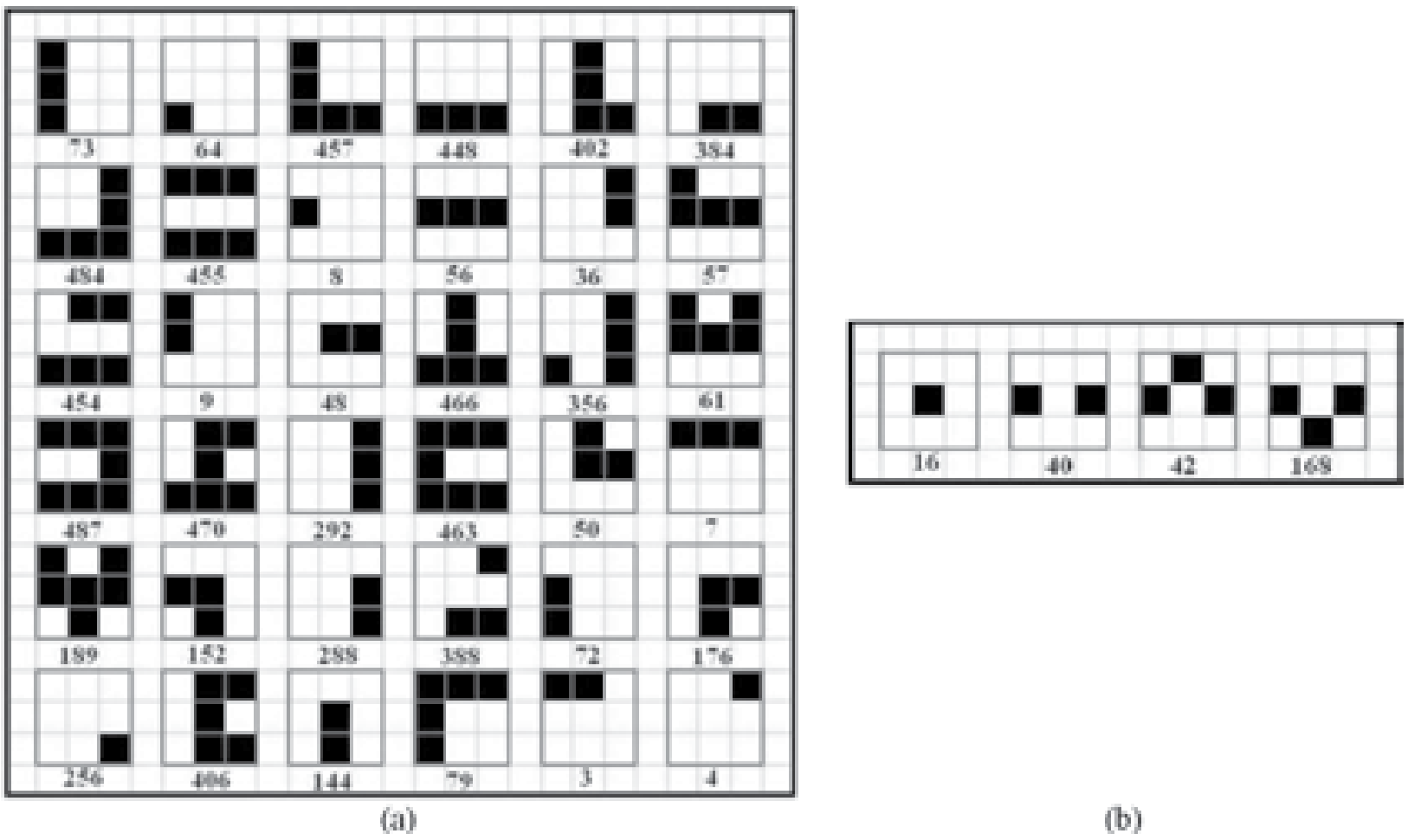

FIGURE 5
All 114 Ma'qeli script patterns are generated by means of (a) 36 body rules and (b) four dot rules. The rule’s number, which is written below each 3×3-cells, presents the sum of binary value of filled cells.

### 3.2 Word and Sentence Generation Using Ma'qeli Patterns

In order to generate different words and construct sentences, additional restrictions should be observed. For the reason that Persian script is cursive in the right to left direction, connectivity rules must be obeyed in word generation, and the connection side should be specified. Four letters family {ا, د, ر, و} have no medial and final forms, so they cannot be connected to other letters from left, see Fig. 2. It may, however, be noted that other letters’ family do not have this limitation and can be connected to other letters from both sides. With regard to the mentioned criteria, if the current block contains a left connected letter, the next block commences with no spaces; otherwise, the next block commences with one cell space.

Considering a base line is the most important precondition for generating a well-form sentence. To achieve this aim, three simple rules are added to each block’s rules which are Rule#, Start, and End. Rule# is symbolized by a number and is composed of two parts itself in which the least significant digit shows the group of a letter (Initial = 1, Medial = 2, Final = 3, and Isolated = 4) and other digit(s) shows the alphabet placement of that letter.

| Figure | Rule# | B0 | B1 | B2 | B3 | B4 | B5 | B6 | B7 | B8 | Start | End |
|---|---|---|---|---|---|---|---|---|---|---|---|---|
| 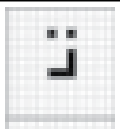 | 41 | - | - | 40 | - | - | 484 | - | - | - | 58 | 56 |
| 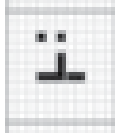 | 42 | - | 40 | - | - | 448 | 457 | - | - | - | 58 | 46 |
| 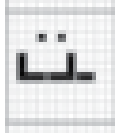 | 43 | - | 40 | - | - | 448 | 457 | - | - | - | 58 | 37 |
| 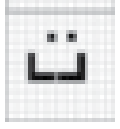 | 44 | - | 40 | - | - | 448 | 73 | - | - | - | 56 | 37 |

TABLE 1
Different rules for producing the pattern of letter “ت” in Ma'qeli script.

The Start and the End rules are presented in the form of $ij$, where $i$ ($i = 0, 1, …, 8$) shows the $i^{th}$ tessellate in the letter block, and $j$ ($j = 0, 1, …, 8$) shows the $j^{th}$ cell in the $i^{th}$ tessellate. In fact, these rules regulate the initial and final cells of a block location such that each letter places on the base line. As an example, Table 1 tabulates 12 rules of a block for producing the letter “ت.” The overall procedure of generating a string using Ma›qeli script is as follows below:

---

**Generating a string using Ma'qeli script**

---

**Input:** An array of string, Table of rules
**Output:** A string in the form of Ma'qeli Script

**Output** Ma'qeli_Script(**Input**)
**Begin**

*Step 1:* Get the current character and search through the alphabet file to examine whether it is Persian or not

*Step 2:* If the current character does not find in the alphabet file go to **End**

*Step 3:* Scan the left and right neighborhoods of character in the string to find whether it is connective or not

*Step 4:* Based on output of Step 3, select the proper **Rule#** from rule’s table and perform **B0-B8**, **Start**, and **End** rules

*Step 5:* If the character belongs to the set of {space, isolated, final}, put a space in output by shifting current block with the amount of 1 cell

*Step 6:* If there is any character go to *Step 1.*

**End**

---

# 4. EXPERIMENTAL RESULTS

As is stated in the previous section, the proposed method has the capability of producing sentences without any limitation using block cellular automata and Margolus neighborhood such that the base line, as an underlying principle, is carefully observed. Fig. 6 illustrates two Persian poems, which are written using Ma'qeli script. In order to demonstrate the efficiency of the proposed method, several experiments are conducted, and the capability of generating letters, words, and sentences are examined by means of 1D and 2D synchronous cellular automata with different rules and neighborhoods.

## 4.1 Ma'qeli script generation using 1D synchronous cellular automata

1D elementary cellular automata are the simplest form of automata with different applications; however, they have several problems in situation in which they are utilized in generating Ma'qeli script. The most challenging reason is that they should obey pre-defined rules. In this manner, Aleph, which is written in the form of “ا,” is the only letter that can be produced by this type of automata in which the rule’s number 4, 12, 36, 44, 68, 76, 100, 108, 132, 140, 164, 172, 196, 204, 228, or 236 needs to be utilized. Fig. 7 illustrates one cell with rule number 4 for generation Aleph pattern.

Besides the mentioned limitation, this scheme has other shortcomings which are extracting rules for each letter is time consuming and difficult. Also even by utilizing the set of complicated rules, problems concerning the words production are considerable. These problems occure as a result of similarity between letters, and their different appearance form in a word.

## 4.2 Ma'qeli script generation using 2D synchronous cellular automata

The nature of letters and weakness of 1D cellular automaton directed us to examine 2D cellular automata in which three neighborhoods including von Neumann, Moore, and extended Moore are considered for generating Ma'qeli letters and words. Although these neighborhoods have the capability of using

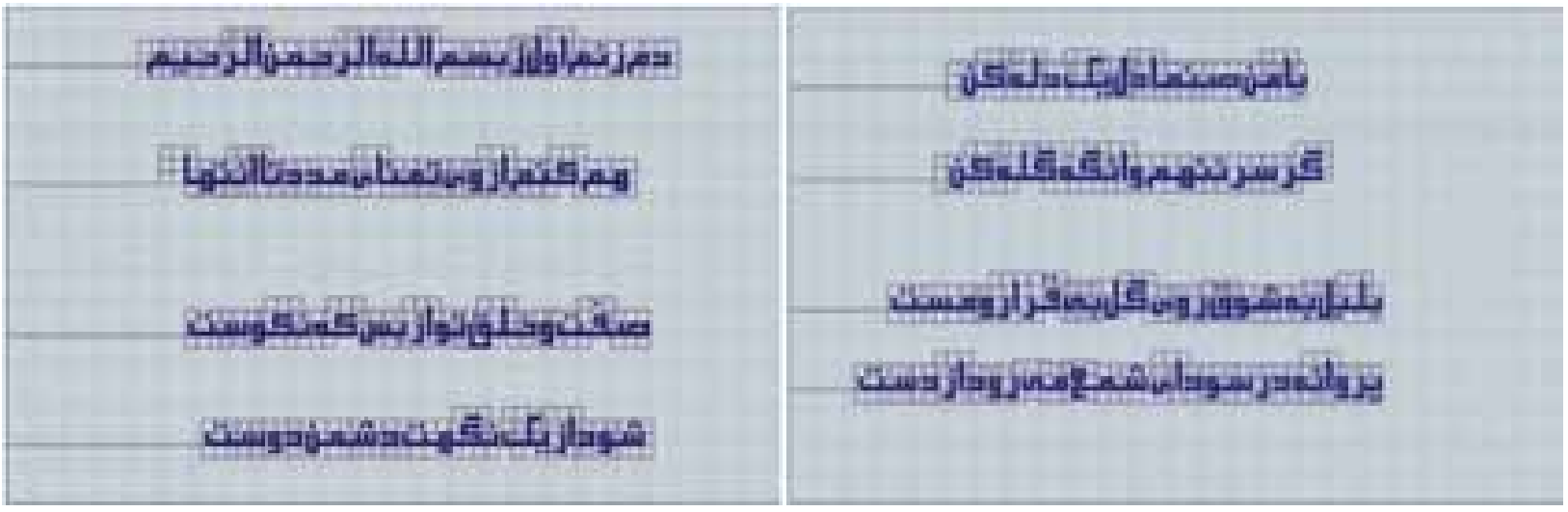

FIGURE 6
Two Persian poems, which are written using Ma'qeli script. These outputs are generated in the “Microsoft Visual Studio.Net 2008” environment.

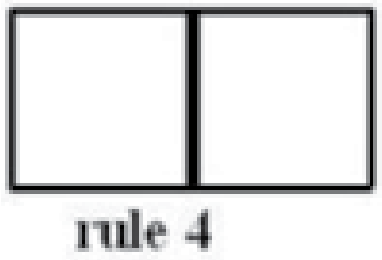

FIGURE 7
1D synchronous cellular automata in which the rules number 4 is utilized to produce Aleph in letter and word generation, they suffer from defects, which without loss of generality we describe them by a sample.

The von Neumann neighborhood (see Fig. 3a) can facilitate generating all letters through the use of several rules, although it is not free from defects. As shown in Fig. 8, the process of generating the pattern of letter “ب” faces a major problem regarding the production of the underneath dot, along with the high time complexity and a bad-formed illustration for this letter. This letter can be generated by the following transitional rules:

**Transitional rules for generation the pattern of letter “ب” using von Neumann neighborhood**

```
1. for n=1 to 2 do
    a. if ( N= =1) then S=1
       // where N and S stand for North and South neighborhoods, respectively.
2. for n=1 to 5 do
    a. if ( E= =1) then W=1
       // where E and W stand for East and West neighborhoods, respectively.
3. for n=1 to 2 do
    a. if ( S= =1) then N=1
```

Moreover, this neighborhood cannot produce words in view of the fact that the word generation process needs to observe the location of each letter based on the previous letter, which is impossible in a considerable number of cases using the structure of von Neumann neighborhood. Despite the fact that the Moore neighborhood checks more cells than von Neumann does, it is observed in the course of experiments (Fig. 9) that it can produce Kufic form of letter “ب,” but it still suffers from same defects and can only reduce the steps of producing letters a bit.

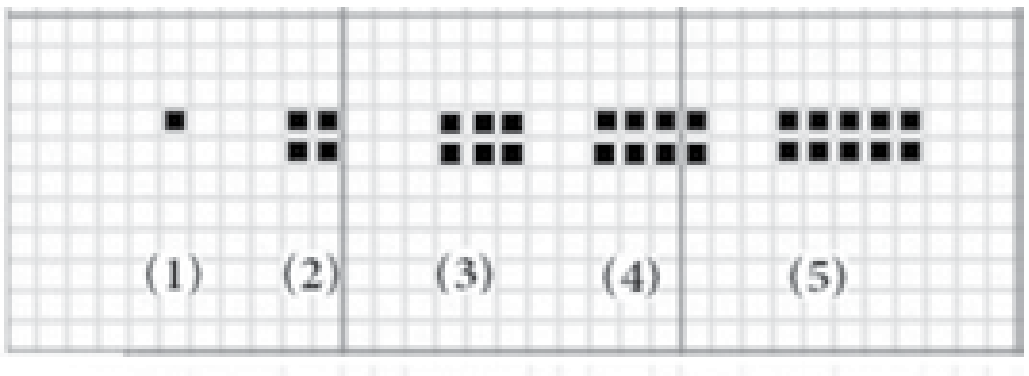

FIGURE 8
The process of generating the pattern of letter “ب” using von Neumann neighborhoods.

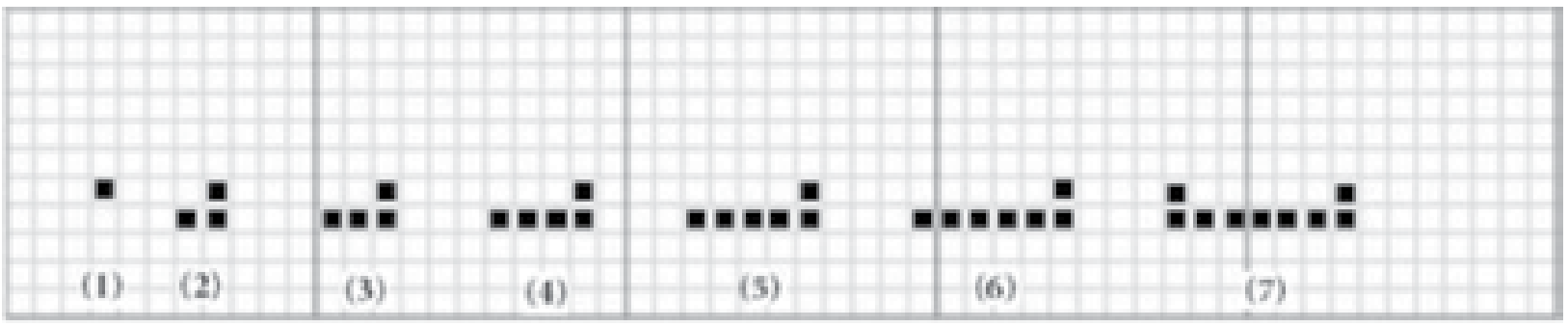

FIGURE 9
The process of generating the pattern of letter “ب” using Moore neighborhoods.

This letter can be produced by the following transitional rules:

**Transitional rules for generation the pattern of letter “ب” using Moore neighborhood**

```
1.  if (N= =1) then
    {
        S=1;
        SW=1; // where SW stands for South-West neighborhood
    }
2.  for i=1 to 5 do
        if (E= =1) then
        {
            W=1;
            NW=1; //where NW stands for North-West neighborhood
        }
        if (S= =1) then N=1;
```

In order to resolve the mentioned weakness, the impact of using extended Moore neighborhood is examined, in which the cellular automata can supervise 25 cells simultaneously. In light of the fact that defined rules for this neighborhood have the capability of regulating more cells, it seems to have got rarely eased the process of word generation.

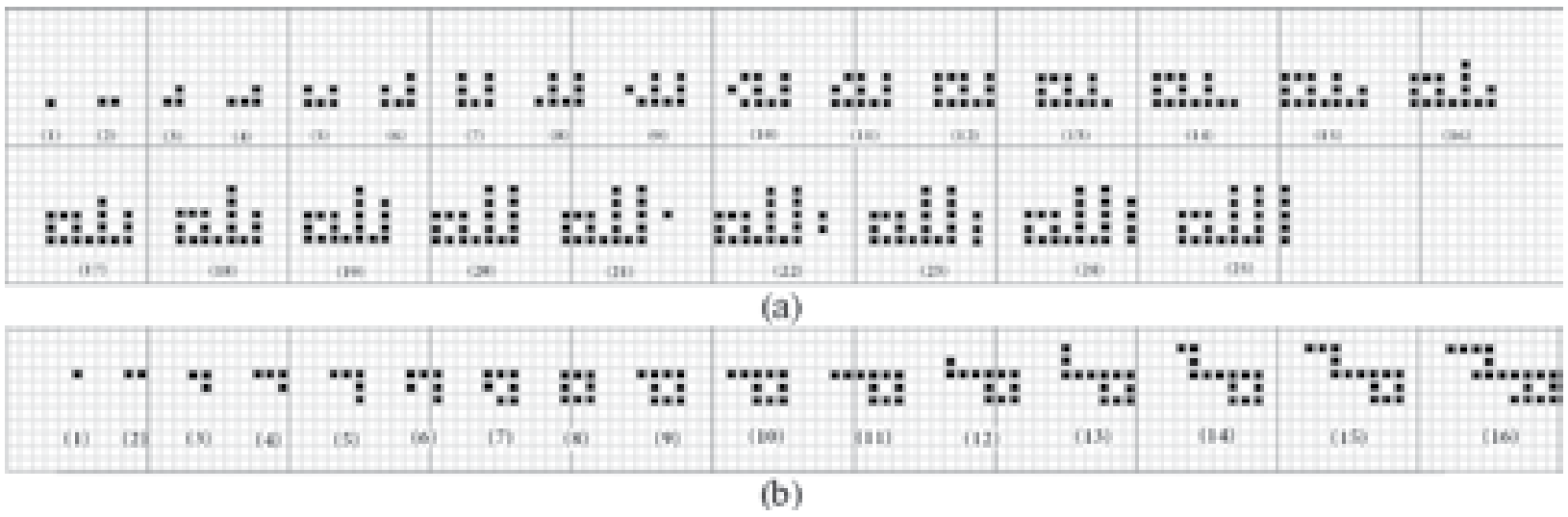

FIGURE 10
The procedure of generating (a) “Allah” and (b) “Muhammad” using Ma'qeli script and extended Moore neighborhood.

Minoofam and Bastanfard [13] utilized this neighborhood with the aim of simulating the holly word of “Muhammad” with Ma'qeli script and this neighborhood. They reported this procedure takes 25 steps of rule execution, and the results are promising (see Fig 10a). In order to achieve this aim, they combined predefined rules with XOR operator, which are as follows below:

| **Rules for producing holly word “Allah” with XOR operator (⊗) in Ma'qeli script** | |
| --- | --- |
| **1.** Consider a central cell, $C_i$, and apply the following rules to:<br>//E, W, N, and S stand for East, West, North, and South neighborhood, respectively. | |
| **1.1.** $E_i$ | **1.13** $W_i \otimes WW_i \otimes NWW_i \otimes NNWW_i$ |
| **1.2** $S_i \otimes SW_i$ | **1.14** $S_i \otimes SW_i \otimes SWW_i \otimes WW_i \otimes NWW_i$ |
| **1.3** $E_i \otimes EE_i \otimes NEE_i$ | **1.15** $S_i \otimes SS_i \otimes SSWW_i \otimes SSEE_i \otimes SWW_i$ |
| **1.4** $S_i \otimes SE_i \otimes SEE_i \otimes EE_i$ | **1.16** $S_i \otimes SS_i \otimes SSW_i \otimes SSWW_i \otimes SWW_i \otimes WW_i \otimes NWW_i$ |
| **1.5** $S_i \otimes SS_i \otimes SSW_i \otimes SSWW_i \otimes SWW_i$ | **1.17** $S_i \otimes SS_i \otimes SSEE_i \otimes SSWW_i$ |
| **1.6** $S_i \otimes SS_i \otimes SSE_i \otimes SSEE_i \otimes SEE_i \otimes EE_i$ | **1.18** $S_i \otimes SS_i \otimes WW_i \otimes NWW_i \otimes SWW_i \otimes SSWW_i$ |
| **1.7** $E_i \otimes EE_i \otimes NNE_i \otimes NE_i$ | **1.19** $S_i \otimes SS_i \otimes SSWW_i \otimes SWW_i \otimes WW_i$ |
| **1.8** $SE_i \otimes SEE_i \otimes EE_i \otimes NEE_i$ | **1.20** $WW_i \otimes NWW_i \otimes NNWW_i \otimes SWW_i \otimes SSWW_i$ |
| **1.9** $SW_i \otimes SE_i \otimes SS_i \otimes SSEi \otimes SSEE_i \otimes E_i$ | **1.21** $N_i \otimes NWW_i \otimes WW_i \otimes SWW_i \otimes NNWW_i$ |
| **1.10** $E_i \otimes EE_i \otimes N_i \otimes NEE_i \otimes NNE_i \otimes NNEE_i$ | **1.22** $WW_i \otimes NWW_i \otimes NNWW_i \otimes N_i \otimes NN_i$ |
| **1.11** $S_i \otimes SS_i \otimes SSE_i \otimes SSEE_i \otimes SEE_i \otimes E_i \otimes EE_i$ | **1.23** $S_i \otimes SS_i \otimes WW_i \otimes NWW_i \otimes SWW_i \otimes SSWW_i$ |
| **1.12** $W_i \otimes WW_i \otimes NW_i \otimes NNW_i$ | **1.7** $S_i \otimes SS_i \otimes WW_i \otimes SWW_i \otimes SSWW_i$ |

Along the lines of that work, the rules for generating holly word of “Muhammad” is produced by this experiment; however, it is observed that rule which is utilized for generating the letter “ـح” deforms the shape of letter “ـم” which places at the beginning of this word on account of similarity with other rules, see Fig. 10b. Rules for producing holly word “Muhammad” with XOR operator in Ma'qeli script are as follows:

| **Rules for producing holly word “Muhammad” with XOR operator (⊗) in Ma'qeli script** | |
| --- | --- |
| **1.** Consider a central cell, $C_i$, and apply the following rules to:<br>//E, W, N, and S stand for East, West, North, and South neighborhood, respectively | |
| **1.1.** $E_i$ | **1.9.** $E_i \otimes EE_i \otimes SEE_i \otimes SSEE_i$ |
| **1.2.** $N_i \otimes NW_i$ | **1.10.** $E_i \otimes EE_i$ |
| **1.3.** $E_i \otimes EE_i \otimes SEE_i$ | **1.11.** $S_i \otimes SE_i \otimes SEE_i$ |
| **1.4.** $N_i \otimes NN_i \otimes NNW_i \otimes NNWW_i$ | **1.12.** $S_i \otimes SS_i \otimes SSE_i \otimes SSEE_i$ |
| **1.5.** $N_i \otimes NE_i \otimes NNEE_i \otimes EE_i \otimes SEE_i$ | **1.13.** $E_i \otimes SE_i \otimes SSE_i \otimes SSEE_i$ |
| **1.6.** $E_i \otimes NE_i \otimes NNE_i \otimes NN_i \otimes NNW_i$ | **1.14.** $E_i \otimes EE_i \otimes SEE_i \otimes SSEE_i$ |
| **1.7.** $N_i \otimes NN_i \otimes NNE_i \otimes NNEE_i \otimes NEE_i \otimes EE_i \otimes E_i$ | **1.15.** $E_i \otimes EE_i$ |
| **1.8.** $E_i \otimes SE_i \otimes SSE_i \otimes EE_i \otimes SSEE_i$ | |

**// As the rule number 10 and rule number 15 follow the same structure, procedure of generating holly word “Muhammad” faces problem in step 15.**

With respect to the obtained results, it is reasonable to claim that the proposed method has a considerable number of advantages over the observed competi-tive methods. For instance, as the proposed method works based on the separated rules, generating patterns of a word can be assigned to a parallel machine. Nevertheless, for other neighbors an adequate algorithm should be design which in the current state, it seems to be impossible. Extendibility and rule extraction are two important criteria for comparing letter generation algorithms. Extendibility means the extracted rules can be applied to produce other languages letters or pattern with a bit modification, and this issue can be seen in Margolus neighbor. As is shown in this paper, the extracted rules for von Neumann, Moore, and extended Moore neighbors for generating letters as well as words are very complicated and in some cases are not applicable for word generation. Therefore, it is reasonable mentioning that the propose algorithm have simple rules and extendable.

Despite the fact that the obtained results are very favorable, and the proposed method tends to have the capability of being utilized in generating similar pattern, we should mention that the proposed method is not free from shortcomings. Initial and final forms of “ج” and “چ” cannot be produced, albeit this problem can be traced back to the predefined pattern for these letters in Ma'qeli script. If the size of letters is allowed to be modified this problem can be solved adequately; however, this alternation violates the infrastructure of this script.

## 5. CONCLUSION

We design cellular automaton based algorithms for generating the ancient Persian script Ma'qeli. We demonstrate how letters of the script can be produced using block cellular automata with Margolus neighborhood. We found a set of optimal (in terms of generation time and richness of letters/words produced) rules to generate complex Persian cursive words. The contribution towards this study has a number of advantages, and has the capability of applying to several domains. First, the script, as a graphical primitive, can be used in computer games and animations. The script can also be used in industrial applications when displaying sentences in 7-segments or dot matrix monitors. We also envisage a possible usage in CAD software in case of cultural heritages, handicrafts and the calligraphies woven through the carpets. In order to demonstrate the efficiency of the proposed method, a set of experiments is conducted on generating holly words “Allah” and “Muhammad” with von Neumann, Moore, and Extended Moore neighborhoods so as to compare with Margolus neighborhood. It was observed in the course of experiments that the proposed method is simple for generating words and sentences, as it can produce each letter with just one rule. In conclusion, it is worth mentioning that using L-Systems in the future works can eliminate the overhead of constructing initial blocks in the proposed method.